\documentclass[conference]{IEEEtran}
\IEEEoverridecommandlockouts
\usepackage{cite}
\usepackage{amsmath,amssymb,amsfonts}
\usepackage{amsthm}

\usepackage{algorithmic}
\usepackage{graphicx}
\usepackage{textcomp}
\usepackage{arydshln}
\usepackage{xcolor}
\usepackage{pifont}
\usepackage{multirow}
\usepackage{tabularx}
\usepackage{array}
\usepackage{makecell}
\usepackage{footmisc}
\usepackage[most]{tcolorbox}
\newcommand{\xmark}{\textcolor{red}{\ding{55}}}%
\usepackage{adjustbox}

\usepackage[most]{tcolorbox}
\usepackage{hyperref}
\usepackage{cleveref}
\def\BibTeX{{\rm B\kern-.05em{\sc i\kern-.025em b}\kern-.08em
    T\kern-.1667em\lower.7ex\hbox{E}\kern-.125emX}}

\tcbuselibrary{skins, breakable}

\newtcolorbox{lessonbox}[2][]{%
  enhanced,
  colback=blue!5,
  colframe=blue!60!black,
  coltitle=black,
  colbacktitle=white,
  fonttitle=\bfseries,
  title=#2,
  sharp corners,
  boxrule=0.6pt,
  width=\linewidth,
  breakable,
  boxsep=2pt,
  left=4pt, right=4pt,
  top=2pt, bottom=2pt,
  before skip=6pt,
  after skip=6pt,
  #1
}

\usepackage{enumitem}

\newtcolorbox{lessonlist}{
    colback=blue!5!white,
    colframe=blue!40!black,
    boxrule=0.5pt,
    arc=2pt,
    left=4pt,
    right=4pt,
    top=4pt,
    bottom=4pt
}

\usepackage{booktabs,colortbl,xcolor,siunitx}
\definecolor{rkbest}{HTML}{D9EFDF}
\definecolor{rkmid}{HTML}{FBEFD0}
\definecolor{rkworst}{HTML}{F8DEDE}
\usepackage{amsmath}

\theoremstyle{remark}

\theoremstyle{plain}

\crefname{paragraph}{paragraph}{paragraphs}
\Crefname{paragraph}{Paragraph}{Paragraphs}
\begin{document}

\title{Supernova: Scaling Vector Search Evaluation to 10 Billion Vectors}

\author{
\IEEEauthorblockN{
Seth Ockerman\textsuperscript{1},
Nathan LeRoy\textsuperscript{2},
Athos Georgiou\textsuperscript{3},
Marco Vasquez\textsuperscript{4},
Seth Wolfgang\textsuperscript{5},
Kyle Chard\textsuperscript{7,6},\\
Matthieu Dorier\textsuperscript{6},
Ian Foster\textsuperscript{6,7},
Amal Gueroudji\textsuperscript{6},
Robert Latham\textsuperscript{6},
Tanwi Mallick\textsuperscript{6},
Alexis Musaelyan\textsuperscript{2},\\
Brian O'Grady\textsuperscript{2},
Song Young Oh\textsuperscript{7},
Robert Ross\textsuperscript{6},
Robert Underwood\textsuperscript{6},
Shivaram Venkataraman\textsuperscript{8}
}
\IEEEauthorblockA{
\textsuperscript{1}University of Wisconsin--Madison,
\textsuperscript{2}Qdrant Labs,
\textsuperscript{3}Vultr,
\textsuperscript{4}Independent AI Research Engineer,\\
\textsuperscript{5}Indiana University Bloomington,
\textsuperscript{6}Argonne National Laboratory,
\textsuperscript{7}University of Chicago,
\textsuperscript{8}ETH Zurich
}
}

\maketitle

\begin{abstract}
Vector database (VDB) benchmarks have not kept pace with the scale and complexity of modern retrieval workloads. Many lack filtered, sparse, or multi-vector retrieval; payloads and metadata; and ground-truth results for recall evaluation. Constructing more representative benchmarks, however, is challenging. Embedding generation must scale across diverse models and frameworks, while nearest-neighbor search (NN-search) must process billions of vectors that exceed the storage capacity of a single node. To address these needs, we present Supernova, an open-source toolkit for distributed embedding generation and scalable NN-search. Using Supernova, we release three benchmarks, including Qdrant-FineWeb-10B (Q-FineWeb-10B), a 50+~TiB benchmark with 10 billion dense and 10 billion sparse vectors alongside FineWeb text and metadata. Across dense, sparse, multi-vector, and filtered search, Supernova matches or exceeds existing baselines, outperforming FAISS's and cuVS's dense search by up to 2.17$\times$ and 3.65$\times$, respectively. Furthermore, we compute exact ground truth for 120,000 dense, sparse, and filtered queries over Q-FineWeb-10B in 41.6 minutes using 20 EC2 instances for only \$32.41. Together, these results establish Supernova as a practical tool for large-scale benchmark generation and a high-performance baseline for exact search across diverse retrieval workloads.
\end{abstract}
\begin{IEEEkeywords}
similarity search, nearest neighbor search, benchmarking, vector databases
\end{IEEEkeywords}

\section{Introduction}
\label{sec:intro}

Vector databases (VDBs) have become essential infrastructure for modern artificial intelligence (AI) applications~\cite{pan2023surveyvectordatabasemanagement}. By representing unstructured data (e.g., text and images) as embeddings~\cite{mikolov2013efficientestimationwordrepresentations,pennington-etal-2014-glove}, VDBs enable generative and agentic systems to retrieve semantically relevant information from large corpora~\cite{Smurf2025,sarmah2024hybridragintegratingknowledgegraphs,zhong2023memorybankenhancinglargelanguage,lewisRetrievalAugmentedGenerationKnowledgeIntensive}. The scale of these retrieval workloads continues to grow, with embedding collections reaching billions of vectors~\cite{schuhmann2022laion5bopenlargescaledataset,dino10b_2025,simhadri2022bigann,gadre2023datacomp}. Simultaneously, search methods are becoming more diverse, incorporating sparse and multi-vector representations ~\cite{formal2021spladev2sparselexical,santhanam2022colbertv2effectiveefficientretrieval,bge-m3}, as well as filtering over metadata attributes (filtered search) ~\cite{iff2026benchmarkingfilteredapproximatenearest,FilterdDiskANN_Gollapudi2023,milvus_vdbbench_2025}. Realistic VDB evaluation therefore requires benchmarks that reflect both the scale and diversity of modern retrieval workloads.

\begin{figure}[t]
 \centering
  \includegraphics[width=\columnwidth]{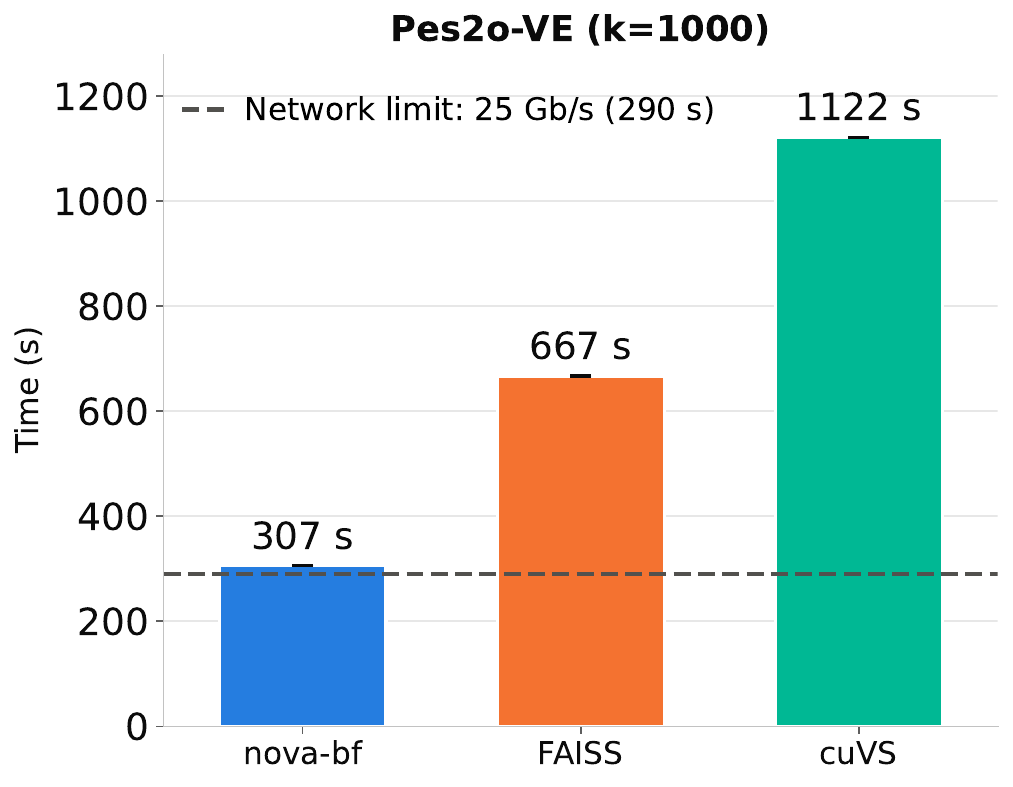}
\caption{Ground-truth search performance (median of three runs with min/max bar) on Pes2o-VE on an EC2 instance with an NVIDIA A10G GPU (g5.8xlarge) for FAISS, cuVS, and \texttt{nova-bf}, our brute-force search tool. The dotted line shows the theoretical minimum search time. Each system uses the same S3 reader, performs a single-file warm-up, tunes hyperparameters prior to search, and overlaps data movement, search, and result merging (see \Cref{sec:hetro_workloads}).}
\label{fig:ground_truth_motivation}
\vspace{-15pt}
\end{figure}

Existing open-source VDB benchmarks, defined as an embedding corpus paired with a query set, fall short of these requirements. Many benchmarks contain fewer than 10 million vectors~\cite{aumuller2018annbenchmarksbenchmarkingtoolapproximate}, limiting their ability to expose performance challenges at scale~\cite{fan2024surveyragmeetingllms}. Most benchmarks focus on dense search, with limited support for filtered, sparse, or multi-vector retrieval~\cite{ockerman2026coreshurtsvectordatabase,simhadri2022bigann,yandex_t2i_2021,jaasaari2026vibevectorindexbenchmark}; furthermore, benchmarks often omit the source content associated with each embedding, hindering evaluation of how retrieval affects end-to-end application performance, or lack the ground-truth results needed to assess retrieval accuracy~\cite{gadre2023datacomp,schuhmann2022laion5bopenlargescaledataset,bruch2025investigatingscalabilityapproximatesparse,zhu2025msmarcocolbert}. Ground-truth results are particularly important because VDBs employ different approximate nearest-neighbor (ANN) search methods that trade search performance for accuracy~\cite{malkov2018efficientrobustapproximatenearest,subramanya2019diskann}. These shortcomings reflect a broader challenge: no single benchmark can fully capture the breadth of existing and emerging retrieval paradigms. Therefore, while individual benchmarks can address specific gaps, a longer-term solution requires reusable infrastructure that makes their construction scalable and cost-effective.

The cost of benchmark construction primarily stems from two tasks: embedding generation and ground-truth NN-search. While options to optimize embedding generation vary across models, scalable ground-truth computation is a shared problem. Existing libraries such as FAISS~\cite{douze2024faiss} and cuVS~\cite{cuvs} provide optimized GPU primitives for NN-search. However, treating each batch as an independent search overlooks opportunities for substantial end-to-end performance improvements for large-scale search. As shown in \Cref{fig:ground_truth_motivation}, FAISS and cuVS take 2.3$\times$ and 3.87$\times$ the theoretical lower bound \cite{roofline2009} set by the network bandwidth, respectively, on an 88 million 2560-D embedding dataset from prior work (Pes2o-VE~\cite{ockerman2026coreshurtsvectordatabase}). Furthermore, neither library provides a unified solution for dense, sparse, multi-vector, and filtered search.

To address these challenges, we present Supernova, an open-source toolkit for constructing large-scale vector search benchmarks. Supernova exploits the natural parallelism of embedding generation through distributed execution and preserves source content and metadata alongside the generated embeddings. Its embedding tool, \texttt{nova-embed}, exposes a simple, extensible interface for integrating embedding backends, with current support for SentenceTransformers~\cite{reimers2019sentencebertsentenceembeddingsusing}, vLLM~\cite{kwon2023efficientmemorymanagementlarge}, OpenAI~\cite{neelakantan2022textcodeembeddingscontrastive}, FastEmbed~\cite{qdrant_fastembed}, OpenCLIP~\cite{ilharco_gabriel_2021_5143773}, PyLate~\cite{chaffin2025pylateflexibletrainingretrieval}, and ColPali~\cite{faysse2025colpali}. Supernova also provides a ground-truth engine, \texttt{nova-bf}, that combines specialized GPU kernels for dense, sparse, and multi-vector search; work sharing; and numerically safe pruning to accelerate exact NN-search. These capabilities enable \texttt{nova-bf} to operate within 5.8\% of the theoretical network-bandwidth lower bound on Pes2o-VE (\cref{fig:ground_truth_motivation}), substantially outperforming existing libraries.

To evaluate ground-truth generation at billion-vector scale, we generate and release Q-FineWeb-10B, a benchmark exceeding 50~TiB with over 10 billion web documents, dense and sparse embeddings, source content, and metadata. Using \texttt{nova-bf}, we compute top-$1000$ ground-truth results for 120,000 dense, sparse, and filtered queries in under 45 minutes for only \$32.41 on Amazon EC2, demonstrating that ground-truth generation at this scale is practical using readily available cloud infrastructure. We also generate Coyo-VE~\cite{qwen3vlembedding,kakaobrain2022coyo}, a 15-million-vector multimodal benchmark, and PubMed-MV~\cite{bge-m3,nlm_pubmed_dataset}, a 23-million-record benchmark with dense, sparse, and multi-vector representations that comprise over 8 billion token-level embeddings. In summary, this paper makes the following contributions:

\begin{itemize}
\item We present Supernova,\footnote{\url{https://github.com/qdrant-labs/supernova}} a tool for constructing large-scale vector search benchmarks that supports distributed embedding generation, ground-truth computation, and retrieval evaluation.

\item We develop \texttt{nova-bf}, a GPU-accelerated ground-truth engine with specialized kernels for dense, sparse, multi-vector, and filtered search. It demonstrates competitive performance across the four evaluated workloads, with speedups of up to 2.17$\times$, 7.1$\times$, 3.14$\times$, and 3.82$\times$ for dense, sparse, multi-vector, and filtered search, respectively, compared to the best-performing baseline.

\item We release three benchmarks spanning diverse retrieval workloads: Q-FineWeb-10B,\footnote{\url{https://huggingface.co/datasets/Qdrant/FineWeb-10B}} Coyo-VE,\footnote{\url{https://huggingface.co/datasets/Qdrant/Coyo-VE}} and PubMed-MV.\footnote{\url{https://huggingface.co/datasets/Qdrant/PubMed-MV}} To the best of our knowledge, Q-FineWeb-10B is the largest publicly available VDB benchmark with both queries and ground-truth results, while PubMed-MV is the largest publicly available multi-vector benchmark.
\end{itemize}

\section{Background and Related Work}
To contextualize Supernova’s contributions, we first review VDB fundamentals in \Cref{sec:vdb_background}. We then examine existing benchmarks in \Cref{sec:benchmarks_background}. Finally, we survey existing tools for generating vector benchmarks, with a focus on NN-search libraries in \Cref{sec:existing_tooling_background}.

\subsection{Modern Retrieval and Modeling Realistic Queries}
\label{sec:vdb_background}

{
\setlength{\tabcolsep}{5pt}
\begin{table*}[t]

\caption{Summary of common open-source benchmarks and those introduced in this work (\textbf{bolded}). ``Vector Size" denotes only embeddings; ``Metadata \& Payload Size" denotes associated source/metadata. Sizes are best-effort estimates (see \Cref{sec:benchmarks_background}).}
\label{tab:existingBenchmarks}
\centering
\scalebox{0.75}{%
\begin{tabular}{|c|c|c|c|c|c|c|c|c|c|c|}
\hline
\textbf{Benchmark} &
\textbf{Model} &
\textbf{Modality} &
\makecell{\textbf{Vector}\\\textbf{Dim}} &
\makecell{\textbf{Precision}} &
\makecell{\textbf{Vector}\\\textbf{Size}} &
\makecell{\textbf{Metadata \&}\\\textbf{Payload Size}} &
\textbf{\# Dense} &
\textbf{\# Sparse} &
\makecell{\textbf{\# Multi-}\\\textbf{Vectors (Tokens)}} &
\makecell{\textbf{Provided k-NN}\\\textbf{Ground Truth}} \\
\hline

YFCC-10M \cite{simhadri2024resultsbigannneurips23} &
CLIP &
image &
192 &
\texttt{uint8} &
1.79~GiB &
0.88~GiB &
10,000,000 &
\xmark &
\xmark &
Dense, Filtered \\
\hline

\makecell{MSMARCO-Sparse} \cite{bruch2025investigatingscalabilityapproximatesparse} &
\makecell{SPLADE cocondenser-\\
ensembledistil} &
text &
N/A &
\texttt{float32} &
132.68~GiB &
40.38~GiB &
\xmark &
138,363,364 &
\xmark &
Sparse \\
\hline
Deep1B \cite{Yandex2016_Deep1B} &
GoogLeNet &
image &
96 &
\texttt{float32} &
357.63~GiB &
\xmark &
1,000,000,000 &
\xmark &
\xmark &
Dense \\
\hline

\makecell{MSMARCO-AnswerAI} \cite{zhu2025msmarcocolbert} &
\makecell{answerai-colbert-\\small-v1} &
text &
96 &
\texttt{float32} &
213.83~GiB &
2.93~GiB &
\xmark &
\xmark &
597,909,930 &
Multi-Vector \\
\hline

YFCC-100M \cite{bigann_yfccimages_2025} &
\makecell{CLIP-ViT-bigG-\\14-laion2B-39B-b160k} &
image &
1280 &
\texttt{float32} &
470.81~GiB &
\xmark &
98,735,605 &
\xmark &
\xmark &
Dense \\
\hline

\makecell{Yandex-T2I} \cite{yandex_t2i_2021} &
\makecell{Se-ResNext-101,\\DSSM} &
\makecell{text,\\image} &
200 &
\texttt{float32} &
745.06~GiB &
\xmark &
1,000,000,000 &
\xmark &
\xmark &
Dense \\
\hline

Pes2o-VE \cite{ockerman2026coreshurtsvectordatabase} &
\makecell{Qwen3-\\Embedding-4B} &
text &
2560 &
\texttt{float32} &
843.56~GiB &
\xmark &
88,453,763 &
\xmark &
\xmark &
Dense \\
\hline

DINO10B \cite{dino10b_2025,douze2024faiss} &
\makecell{DINOv3-ViT-L/16} &
image &
1024 &
\texttt{uint8} &
9,574~GiB &
\xmark &
10,000,000,000 &
\xmark &
\xmark &
Dense \\
\hline

DataComp-XL \cite{gadre2023datacomp} &
\makecell{CLIP L/14} &
image, text &
\makecell{768} &
\texttt{float16} &
36,618.24~GiB &
$\approx$422,000~GiB &
25,598,002,338 &
\xmark &
\xmark &
\xmark \\
\hline

\textbf{Coyo-VE} &
\makecell{Qwen3-VL-E-2B} &
\makecell{text,\\image} &
2048 &
\texttt{float32} &
117.54~GiB &
5,952.05~GiB &
15,380,795 &
\xmark &
\xmark &
Dense \\
\hline

\textbf{PubMed-MV} &
BGE-M3 &
text &
1024 &
\texttt{float32} &
32,105.19~GiB &
64.35~GiB &
23,898,701 &
23,898,701 &
8,370,222,287 &
\makecell{Dense, Sparse,\\Multi-Vector} \\
\hline

\textbf{Q-FineWeb-10B} &
\makecell{GTE-\\Multilingual} &
text &
768 &
\texttt{float16} &
25,057.94~GiB &
29,350.90~GiB &
10,074,324,060 &
10,074,324,060 &
\xmark &
\makecell{Dense, Sparse,\\Filtered} \\
\hline

\end{tabular}
}
\end{table*}
}

At the core of modern vector retrieval \cite{taipalus2024vector,li2026ragperfendtoendbenchmarkingframework,jiang2026magmamultigraphbasedagentic} are embeddings: vectorized representations of data that map unstructured data into a semantic space where similar items lie near one another~\cite{mikolov2013efficientestimationwordrepresentations,pennington-etal-2014-glove,reimers2019sentencebertsentenceembeddingsusing,lee2025nvembedimprovedtechniquestraining}. Retrieval therefore becomes a NN-search problem~\cite{Muja2014ScalableNN,Gionis1999Similarity,Yianilos1993}: given a query vector, search identifies the $k$ closest embeddings under a chosen distance metric, where these results are commonly referred to as the top-k. This formulation spans multiple types of vector representations: 1) dense vectors, which compress an item into a single learned semantic representation~\cite{qwen3vlembedding}, 2) sparse vectors, which encode weighted lexical features in a high-dimensional space~\cite{formal2021spladev2sparselexical}, and 3) multi-vector representations~\cite{khattab2020colbertefficienteffectivepassage}.
Multi-vectors capture finer-grained information by representing each item as a variable-length set of vectors---often one per token, where a token is a model-defined unit of text such as a word or subword. Let \(Q=\{\mathbf{q}_1,\ldots,\mathbf{q}_{|Q|}\}\) denote the set of query-token embeddings and \(D=\{\mathbf{d}_1,\ldots,\mathbf{d}_{|D|}\}\) denote the set of token-level embeddings for a single item. Similarity is then commonly computed using the MaxSim scoring function~\cite{khattab2020colbertefficienteffectivepassage}, defined as:
\begin{equation}
\label{eq:maxsim}
s(Q,D)
=
\sum_{i=1}^{|Q|}
\max_{1 \le j \le |D|}
\mathbf{q}_i^{\top}\mathbf{d}_j.
\end{equation}

As shown in \Cref{eq:maxsim}, \(\mathbf{q}_i^{\top}\mathbf{d}_j\) measures the similarity between the \(i\)-th query-token embedding and the \(j\)-th document-token embedding, while \(\max_{1 \le j \le |D|}\) selects each query token's strongest match in the document and \(\sum_{i=1}^{|Q|}\) aggregates this evidence into an overall query--document score. This structure preserves fine-grained matching signals that single-vector models compress into a single representation, trading a larger storage footprint and greater computational cost for greater detail~\cite{santhanam2022colbertv2effectiveefficientretrieval,lee2024rethinkingroletokenretrieval,jayaram2026multivector}. However, regardless of the representation, exhaustive comparison against every stored item becomes prohibitively expensive as the corpus grows.

To search large embedding collections efficiently, VDBs use indexes that reduce the number of candidates evaluated, trading some accuracy for speed through ANN search~\cite{Indyk1998_ANN,Gutman1984,Mackenzie2025_Efficent}. ANN accuracy is commonly measured using recall:
\begin{equation}
\mathrm{Recall@}k
= \frac{\left| Results_k
\cap GroundTruth_k \right|}{k}
\label{eq:recall_at_k}
\end{equation}
Recall captures the fraction of true nearest neighbors obtained through exhaustive search (ground truth) that also appear in the approximate top-k results, enabling users to measure the tradeoff between efficiency and accuracy. However, as retrieval workloads become more complex, so do their ground-truth requirements. Searches may include metadata or text predicates, requiring systems to integrate vector search with filter evaluation~\cite{FilterdDiskANN_Gollapudi2023,Wang2023_Filtered,patel2024acornperformantpredicateagnosticsearch}. Retrieval pipelines may also combine representations, using dense or sparse search to generate candidates before reranking them with higher-precision multi-vectors~\cite{martinico2026multivectorrerankingerastrong,macavaney2025efficientconstantspacemultivectorretrieval,Li_2023}. Realistic benchmarks must therefore provide the data needed to evaluate multiple vector representations, filtered search, and multistage retrieval pipelines.

\subsection{Existing Benchmarks}
\label{sec:benchmarks_background}
\Cref{tab:existingBenchmarks} summarizes large-scale VDB benchmarks alongside the new benchmarks introduced in this work.\footnote{Citations in \Cref{tab:existingBenchmarks} refer to the original publication when it provides access to the embeddings; otherwise, we cite a secondary host.}\footnote{LAION-5B, among the largest open-source vector benchmarks reported in the literature~\cite{schuhmann2022laion5bopenlargescaledataset}, is omitted because its complete original embedding set is, to the best of our knowledge, no longer publicly accessible~\cite{relaion}.} Sizes are best-effort estimates normalized to the narrowest representation that reproduces the released values losslessly (see the ``Precision'' column in \Cref{tab:existingBenchmarks}), reducing variation caused solely by serialization choices. Although the listed sizes should be viewed as approximate, the broader patterns highlight gaps in the current benchmark landscape. The largest billion-scale benchmarks focus predominantly on dense retrieval and omit the source data/metadata associated with each embedding. Sparse and multi-vector benchmarks are substantially smaller and typically cover only a single representation type, often without corresponding ground-truth values. Finally, because most corpora are released with only one vector representation, they do not support controlled evaluation of hybrid retrieval methods.

\begin{figure*}[t]
 \centering
  \includegraphics[scale=0.80]{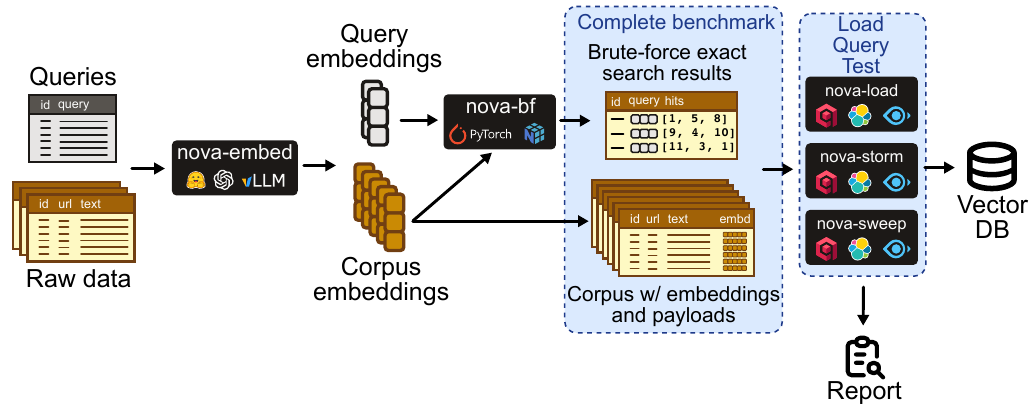}
\caption{Supernova tools, unified through shared input/output conventions and YAML-driven configuration files, enable users to generate complete vector benchmarks, including ground truth; load them into a target vector database; and test various VDB configurations while measuring query speed and recall. }
\label{fig:supernova}
\vspace{-5pt}
\end{figure*}

\subsection{Tools for Benchmark Construction}
\label{sec:existing_tooling_background}
A variety of existing frameworks support individual stages of benchmark construction through embedding generation or NN-search. Existing embedding backends~\cite{reimers2019sentencebertsentenceembeddingsusing,kwon2023efficientmemorymanagementlarge,neelakantan2022textcodeembeddingscontrastive,qdrant_fastembed,ilharco_gabriel_2021_5143773,chaffin2025pylateflexibletrainingretrieval,faysse2025colpali} support a growing range of embedding models, with varying degrees of support for distributed inference. However, these frameworks primarily focus on model execution, leaving orchestration, output management, and metadata preservation to the user. Supernova provides a common, extensible interface to these frameworks that handles these responsibilities and simplifies distributed execution. VIBE~\cite{jaasaari2026vibevectorindexbenchmark}, building on ANN-Benchmarks~\cite{aumuller2018annbenchmarksbenchmarkingtoolapproximate}, also provides tools for embedding and ground-truth generation. However, its primary focus is the comparison of ANN indexes rather than the efficiency and scalability of benchmark construction.

For NN-search, FAISS~\cite{douze2024faiss} and cuVS~\cite{cuvs} provide efficient GPU implementations of exhaustive dense search, while cuVS and SPARe~\cite{Spare2024} support sparse search and PyLate~\cite{chaffin2025pylateflexibletrainingretrieval} supports multi-vector search. However, these libraries primarily provide optimized search primitives, leaving the efficient orchestration of large-scale, distributed search to the user. Additionally, while libraries such as cuVS support filtering through vector identifiers or bitmaps, they lack native evaluation of structured and textual metadata predicates.

Concurrent work with ours accelerates NN-search using conservative error bounds for low-precision tensor core arithmetic~\cite{nguyen2026vectorjoinsgpusql}, with some approaches additionally relying on precomputed corpus projections~\cite{zhao2026certexexactvisualretrieval,Zarc2026}. Supernova employs similar pruning principles but targets streaming search over large corpora without offline preprocessing, while also extending pruning to multi-vector scoring. These approaches are complementary, and future work could explore the use of projection-based pruning within Supernova's execution model.

\section{Supernova: System Design}

We introduce Supernova (\Cref{fig:supernova}), a toolkit for constructing large-scale vector search benchmarks. Supernova provides specialized tools for embedding generation (\texttt{nova-embed}) and ground-truth computation (\texttt{nova-brute-force}/\texttt{nova-bf}), alongside tools for evaluating VDBs through their ingestion (\texttt{nova-load}) and query APIs (\texttt{nova-storm}, \texttt{nova-sweep}). To enable distributed execution, Supernova provides \texttt{nova-dist}, a controller-only orchestration layer built on SkyPilot~\cite{SkyPilot2023} that manages provisioning, scheduling, and fault tolerance across AWS, Slurm, Google Cloud, Azure, and Kubernetes.

\begin{figure*}[t]
 \centering
  \includegraphics[width=\textwidth]{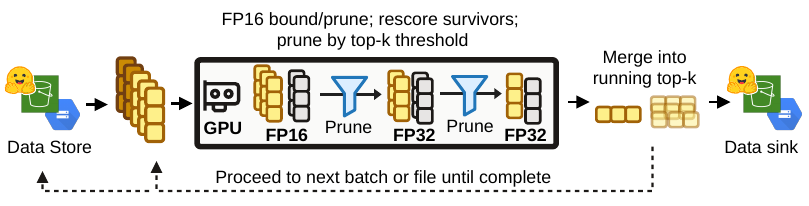}
\caption{Simplified representation of the \texttt{nova-bf} workflow. Data is streamed at file granularity from a data store, processed by the GPU, and merged into the running top-k. Once the entire corpus has been scanned, the result is written to durable storage.}
\label{fig:nova_bf_general}
\vspace{-10pt}
\end{figure*}

While embedding generation is dependent on the benchmark's embedding model, large-scale NN-search presents a common systems challenge across benchmarks. We therefore focus our technical contributions on \texttt{nova-bf}, which searches corpora exceeding available memory by streaming data from storage and maintaining running top-$k$ results. During the search, data retrieval, decoding, and GPU computation are overlapped to improve GPU utilization (\Cref{fig:nova_bf_general}). To scale data movement and computation, the corpus is partitioned across workers, which execute independently while exchanging pruning thresholds through shared storage. Upon completion, worker-local top-$k$ results are merged into global rankings. Building on this distributed architecture, \texttt{nova-bf} addresses three challenges in benchmark ground-truth generation: efficiently supporting heterogeneous retrieval workloads, avoiding redundant data movement and computation across searches, and reducing search costs without sacrificing FP32 accuracy.

\subsection{Supporting Heterogeneous Execution}

To support diverse workloads within a common streaming architecture, \texttt{nova-bf}  provides specialized execution paths for different vector representations and filtering operations.

\subsubsection{Dense Search}
\texttt{nova-bf} processes dense vectors in batches, referred to as \emph{slices}, with a default size of 8,192. Vectors are fetched and decoded by a Rust reader module ahead of GPU execution, keeping the GPU supplied with data and minimizing I/O stalls. Each slice is scored using dense matrix multiplication. Fused Triton kernels~\cite{tillet2019triton} then perform slice-local top-$k$ selection and merge the results into the running top-$k$. This reduces intermediate data movement and kernel-launch overhead while preserving correctness.

\subsubsection{Sparse Search}
Sparse vectors are processed in slices of 8,192 documents by default. To reduce scoring costs, vectors are decoded into compressed sparse row (CSR) format and remapped to the query vocabulary, discarding tokens absent from all queries. \texttt{nova-bf} then reorganizes corpus vectors into token-major posting lists and constructs a dense table of corpus weights for the most frequently queried tokens (\emph{hot tokens}). During search, each GPU thread block scores one query against a group of 512 documents. First, each thread block accumulates the contributions of hot tokens using contiguous memory loads and register-level operations. It then processes the remaining query tokens (\emph{cold tokens}) sequentially, traversing each token's posting list in parallel and adding its contributions to the stored scores. This approach enables contiguous memory access for hot tokens while avoiding unnecessary computation for cold tokens.

\subsubsection{Multi-Vector Search}
To efficiently support variable-length multi-vectors, \texttt{nova-bf} represents each item as a flattened token matrix with an offset array. Token similarities are computed using cuBLAS matrix multiplication, followed by a fused Triton kernel that computes MaxSim scores without intermediate per-document max tensors or extra reduction kernels. Additionally, rather than using a fixed slice size like the dense and sparse paths, multi-vector slices are automatically sized by token-level work. Together, the dense, sparse, and multi-vector paths improve each representation's performance without fragmenting the broader streaming, batching, and top-k execution model.

\subsubsection{Filtered Search}
In addition to representation-specific scoring, \texttt{nova-bf} integrates filtering directly into its search pipeline. Supernova supports equality, set-membership, numeric-range, and tokenized-text predicates, including arbitrary Boolean combinations. For uniform filters, where all queries share the same predicate, \texttt{nova-bf} evaluates the predicate on the CPU and discards nonmatching rows before GPU transfer. For per-query filters, \texttt{nova-bf} uses a hybrid CPU-GPU pipeline. Text predicates are evaluated on the CPU, which is well suited to processing variable-length strings, to produce reusable bitmaps and avoid transferring raw text to the GPU. Structured predicates and Boolean bitmap operations are evaluated on the GPU to exploit its data-parallel execution, constructing query-specific masks as needed during scoring. This hybrid design exploits the complementary strengths of CPUs and GPUs while overlapping predicate evaluation, I/O, and vector scoring.

\subsection{Shared Execution Across Searches}
Although retrieval workloads benefit from specialized execution paths, benchmark construction often involves performing several searches of different types (e.g., dense and filtered) over the same corpus. Executing these searches independently repeats data retrieval, decoding, and potentially computation. To avoid this redundancy, \texttt{nova-bf} enables users to perform multiple searches concurrently; \texttt{nova-bf} reads the required columns for all searches in a single pass, decoding and transferring each vector representation only once per batch. Query representations are similarly loaded and prepared once for reuse across compatible searches. Beyond data movement, searches over the same representation and metric share computation, while searches with different filters share a batch containing the union of their eligible rows. Together, these mechanisms reduce redundant I/O and computation without sacrificing the performance of specialized search paths.

\subsection{Numerically Safe Pruning}
\label{sec:pruning}

 FP32 is the standard full-precision representation for vector search~\cite{douze2024faiss,cuvs,caspari2026corectframeworkevaluatingembedding}, and as \texttt{nova-bf} is designed to compute ground truth, we require that it preserve FP32 scoring accuracy. To reduce computational costs without sacrificing accuracy, \texttt{nova-bf} employs two levels of numerically safe pruning. First, at the \emph{slice} granularity introduced above, \texttt{nova-bf} skips top-$k$ selection and merging for any query whose highest score falls below the query's running top-$k$ threshold. Second, at a finer granularity that we refer to as a \emph{block}, \texttt{nova-bf} uses analytically derived upper bounds on candidate scores to prune them before FP32 scoring. For dense and multi-vector data, these bounds are derived using lower-precision arithmetic, whereas for sparse vectors, they are derived using block-max pruning~\cite{Ding2011Faster,mallia2024fasterlearnedsparseretrieval}. In all cases, candidates are pruned only when they provably\footnote{While complete, the full numerical derivations and correctness proofs of our pruning bounds are currently being revised for clarity and presentation. We plan to release the full written proofs in a subsequent version of this work.} cannot improve the running top-$k$.

To compute bounds for dense and multi-vector search, we select FP16 arithmetic on Tensor Cores to balance pruning effectiveness and computational cost. On NVIDIA A10G GPUs, Tensor Cores offer approximately 4\(\times\) and 8\(\times\) the peak throughput of FP32 arithmetic for FP16 and INT8, respectively. However, we find that the greater numerical error of INT8 limits pruning opportunities, requiring additional FP32 scoring that outweighs its computational savings. For example, on a one-million-vector sample of PubMed-MV's dense vectors, after scanning 90\% of the sample, FP16 is able to safely prune 87.4\% of the remaining query--block pairs, compared to 52.9\% with INT8.

\subsubsection{FP16 Pruning}
\label{sec:fp16Pruning}
For dense search, we partition each slice into blocks of 128 vectors. A corpus block $B$ is pruned for query $q$ when
\begin{equation}
\max_{c \in B} \tilde{s}(q,c) + \varepsilon_q < \tau_q,
\end{equation}
where $\tilde{s}(q,c)$ is the score between query $q$ and corpus vector $c$ computed using the FP16 scoring path, and $\tau_q$ is the lowest FP32 score in the query's current top-$k$. The term $\varepsilon_q$ bounds the worst-case numerical error between $\tilde{s}(q,c)$ and the corresponding FP32 score $s(q,c)$, satisfying $|\tilde{s}(q,c)-s(q,c)| \leq \varepsilon_q$ under the assumed arithmetic model. We derive $\varepsilon_q$ by accounting for error from FP16 input conversion, tensor-core accumulation, FP32 arithmetic, and FP16 underflow. For cosine similarity, the dominant contributions to the error bound can be summarized as
\begin{equation}
  \varepsilon_q \;\approx\;
  \underbrace{u_q + u_c}_{\text{FP16 conversion}}
  + \underbrace{\kappa\,d\,u}_{\text{tensor cores}}
  + \underbrace{d\,u}_{\text{FP32 arithmetic}}
  + \underbrace{\Psi_q}_{\text{underflow}}
\end{equation}

where $d$ is the vector dimension, $u=2^{-24}$ is the FP32 unit roundoff~\cite{higham2002accuracy}, and $u_q,u_c\in\{0,2^{-11}\}$ account for FP16 conversion of the query and corpus vectors, respectively~\cite{IEEEStandard,higham2002accuracy}. The term $\Psi_q$ accounts for FP16 underflow and depends on the vector norms, while $\kappa=4$ is the per-product error coefficient for tensor-core accumulation established based on numerical analysis. This simplified expression captures the main sources of numerical error, following standard floating-point error analysis and the Cauchy--Schwarz inequality~\cite{higham2002accuracy,MaryMikaitis2025}. In practice, the full bound also accounts for smaller rounding effects and errors in computed norms, with the final value rounded upward for safety.

\subsubsection{Extending FP16 Pruning to Multi-Vectors}
For multi-vector search, we treat each document as a block and extend the numerical error bound derived for dense search to MaxSim scoring. The key observation is that taking the maximum of a set of scores does not increase their worst-case error, i.e., if each token-level similarity score has an error of at most $\varepsilon$, the maximum score also has an error of at most $\varepsilon$. Since MaxSim sums these maximum scores across the $n_Q$ query tokens, the total error is bounded by $n_Q\varepsilon$, plus an additional term accounting for rounding during summation. This bound allows us to safely prune a multi-vector when the upper bound on its MaxSim score is below the query's running top-\(k\) threshold.

\subsubsection{Sparse Block-Max Pruning}
For nonnegative sparse vectors, \texttt{nova-bf} adapts block-max pruning~\cite{Ding2011Faster,mallia2024fasterlearnedsparseretrieval} to GPU-parallel exhaustive search. Rather than approximating individual scores, \texttt{nova-bf} partitions each corpus slice into blocks of 64 vectors and computes the maximum weight \(M_{t,B}\) of each token \(t\) within each block \(B\). Given a query $q$ with $m$ nonzero tokens, where $q_t$ denotes the weight of token $t$, the dot-product score of any corpus vector $c \in B$ is bounded by
\begin{equation}
    s(q,c) \leq \sum_{t=1}^{m} q_t M_{t,B} = U(q,B),
\end{equation}
where $U(q,B)$ is the upper bound on the score of any vector in block $B$. Since each query typically contains few nonzero tokens, evaluating this bound is cheaper than scoring every vector in the block. To preserve correctness under FP32 arithmetic, we conservatively inflate the computed bound to account for rounding errors in both bound evaluation and exact scoring, including underflow.

\subsubsection{Distributed Pruning}
In distributed runs, workers independently scan their assigned shards, but their collective results can be leveraged to tighten pruning thresholds more quickly. To exploit this, \texttt{nova-bf} workers periodically share their top-$k$ scores for each query. Each worker then updates their local $\tau_q$ to the $k$-th highest score across its own and its peers' candidates, reduced by a small slack to account for floating-point differences across devices. Because these scores correspond to actual corpus candidates, the resulting threshold is a lower bound on the global $k$-th highest score, preserving exact pruning.

\subsubsection{Activation Thresholds, Runtime Safeguards, and Validation}
To avoid unnecessary overhead, \texttt{nova-bf} enables pruning based on its estimated effectiveness. For dense and multi-vector search, it tracks the fraction of query–block pairs whose maximum score falls below the query's current k-th best score. This value estimates the amount of data likely to be pruned. By default, pruning activates when the estimated fraction reaches 80\% for dense search and 70\% for multi-vector search. Crucially, estimating this value adds minimal overhead, requiring only one block-wise maximum reduction over existing FP32 scores per file. For sparse search, pruning is initially enabled; a lightweight bound kernel identifies blocks that can be skipped by the scoring kernel, and by default, pruning is disabled for 16 slices if fewer than 15\% of query–block pairs are pruned. These defaults were selected based on empirical tuning across multiple benchmarks, and YAML configuration files enable users to adjust the thresholds to their specific workload.

To complement our analytical guarantees, \texttt{nova-bf} verifies the hardware and input assumptions underlying its pruning bounds, falling back to unpruned FP32 scoring when these assumptions cannot be established or runtime violations are detected. We validated FP16 pruning across NVIDIA T4, L4, A10G, V100, and A100 GPUs using seven ANN-Benchmarks datasets~\cite{aumuller2018annbenchmarksbenchmarkingtoolapproximate} and adversarial inputs, observing no incorrect pruning. Similarly, we validated sparse block-max pruning through adversarial tests and comparisons against unpruned execution, obtaining identical top-$k$ results across 100 million returned hits.

\subsection{Supporting Benchmarking Components}
\label{sec:load_sweep_storm}
\texttt{nova-embed} provides a unified pipeline for generating dense, sparse, and multi-vector embeddings from text, images, and multimodal data. A lightweight interface allows new embedding backends to be easily integrated while preserving their model-specific optimizations. To scale across cloud and HPC environments, \texttt{nova-embed} uses stateless workers that independently partition data without inter-worker communication, while also overlapping I/O with inference to sustain GPU utilization. Finally, unlike many embedding frameworks, \texttt{nova-embed} preserves the associated source data and metadata alongside each embedding, simplifying downstream analysis and filtered query construction.

In addition to dataset generation and ground-truth computation, Supernova provides VDB evaluation tools: \texttt{nova-load} inserts data through native APIs, \texttt{nova-storm} runs query workloads, and \texttt{nova-sweep} evaluates configurations across recall, latency, and throughput. These tools currently support Qdrant, Milvus, OpenSearch, and Elasticsearch, intentionally using each system's standard execution paths to expose both its capabilities and limitations. These tools are designed to be extensible through a common API, enabling the community to improve support for existing VDBs and integrate new ones.

\section{Generating Real-World Retrieval Benchmarks}
\label{sec:gen_benchmarks}
To evaluate Supernova's abilities as a benchmark generator, we conduct three case studies, collectively testing embedding generation and dense, sparse, multimodal, multi-vector, and filtered search. Each case study characterizes the dataset produced, including its composition, scale, query workload, and end-to-end construction cost. We seek to address two key questions:

\begin{itemize}
    \item \textbf{Q1:} Can Supernova support a range of embedding models, vector representations, and query types?
    \item \textbf{Q2:} Can \texttt{nova-bf} perform NN-search at scales ranging from millions to billions of vectors, and at what cost?
\end{itemize}
\Cref{sec:coyo_ve} demonstrates multimodal embedding and benchmark construction (Q1), while \Cref{sec:pubmed_mv} evaluates whether Supernova can support multi-vector embedding generation (Q1) and large-scale late-interaction retrieval (Q2). Finally, \Cref{sec:fineweb_10b} focuses on generating ground-truth values using a 10B-vector corpus, testing Supernova's ability to perform search at scale (Q2), as well as support sparse and filtered retrieval (Q1). Together, these case studies establish Supernova's generality and efficiency.

\subsection{Methodology}
To account for variability in EC2 instance availability, we report GPU-hours and compute cost as our primary efficiency metrics. GPU hours are measured over active execution, defined as the period from the start of corpus reads to the completion of result writing. Compute cost is calculated using the active runtime of each instance and its hourly rate on the day of execution. For \texttt{nova-bf}, we also report end-to-end runtime measured as the runtime of the slowest rank plus the distributed merge time, excluding startup time. Additionally, to account for lazy disk initialization,\footnote{EBS volumes restored from a snapshot load each block from S3 on first access; see \url{https://docs.aws.amazon.com/ebs/latest/userguide/initalize-volume.html}.} each node reads the benchmark environment's libraries once before timed execution.

\subsection{Proposed Benchmarks}
\subsubsection{Coyo-VE: Multimodal Embeddings}
\label{sec:coyo_ve}
Coyo-Vector-Embeddings (Coyo-VE) is a dense embedding benchmark designed to represent modern multimodal retrieval workloads. It is built from the Coyo subset of the LLaVA-OneVision-1.5-Mid-Training-85M dataset~\cite{an2025llavaonevision15fullyopenframework},\footnote{\url{https://huggingface.co/datasets/mvp-lab/LLaVA-OneVision-1.5-Mid-Training-85M}} which is derived from Coyo-700M~\cite{kakaobrain2022coyo} and contains paired images and textual captions. We embed each image-caption pair using Qwen3-VL-Embedding-2B~\cite{qwen3vlembedding}, which jointly encodes image and text inputs into a single 2,048-dimensional vector. We selected 25,000 joint image-text pairs from the ImageNet~\cite{ImageNet2009} subset of LLaVA as queries, mimicking a social-media retrieval scenario in which a user searches for posts related to a given image-text query.

Supernova generated the Coyo-VE embeddings using 10 parallel g5.4xlarge instances, each equipped with a single NVIDIA A10G GPU. The embedding pipeline consumed approximately 347 GPU-hours at a total compute cost of \$563. In contrast, we computed ground truth at $k=1000$ in 145.1~s using a single g5.8xlarge instance for less than \$0.10. While Supernova provides the distributed harness, I/O, and orchestration for embedding generation, its computational cost is largely determined by the embedding model. Once embeddings are available, Supernova enables ground-truth computation at a small fraction of the embedding generation cost, making large-scale benchmark construction more practical.

\subsubsection{PubMed-MV: Heterogeneous Representations}
\label{sec:pubmed_mv}
We use Supernova to generate PubMed-Multi-Vector (PubMed-MV), a benchmark made up of 23.9 million abstracts ~\cite{sayers2022database,xiong2024benchmarking}\footnote{\url{https://huggingface.co/datasets/MedRAG/pubmed}} from the PubMed corpus.  PubMed is a large collection of biomedical and life sciences literature. To generate embeddings, we use BGE-M3~\cite{bge-m3}, an embedding model that generates a dense, sparse, and multi-vector representation per document. For queries, we embed 10,000 bioRxiv titles~\cite{muennighoff2023mtebmassivetextembedding}\footnote{\url{https://huggingface.co/datasets/mteb/raw_biorxiv}} in dense, sparse, and multi-vector form, modeling a literature-review scenario where a user aims to retrieve related work.

Using Supernova, we generated dense, sparse, and multi-vector embeddings for just under 24 million abstracts; across 64 parallel g5.2xlarge instances, embedding consumed 143.1 active GPU-hours, producing over 8 billion token-level embeddings for \$173 in compute costs. We use 16 g5.8xlarge instances to compute ground truth for 10,000 source queries, yielding a total of 30,000 dense, sparse, and multi-vector queries/results at $k=1000$. NN-search completed in just under two hours, consuming 28.30 GPU hours at a cost of \$69.34. These results demonstrate that Supernova can generate heterogeneous datasets and compute their ground truth at an accessible cost, lowering the barrier to constructing future multi-vector and hybrid search benchmarks.

\subsubsection{Q-FineWeb-10B: Extreme Scale, Heterogeneous Search}
\label{sec:fineweb_10b}
Unlike the previous two datasets, Q-FineWeb-10B's embeddings were generated by Vultr using NVIDIA DGX-B200s. As such, this section focuses on the process of calculating ground truth rather than embedding generation. Q-FineWeb-10B consists of 10 billion float16 768-D dense vectors and 10 billion sparse vectors, both generated using GTE-Multilingual-Base~\cite{zhang2024mgte} on the FineWeb text corpus~\cite{penedo2024the}. FineWeb is a collection of cleaned, deduplicated English web text derived from Common Crawl, covering a variety of web domains and topics. To build on FineWeb's strengths, we release the embeddings alongside the original text and metadata (e.g., URL, Common Crawl dump, crawl date, language, and language-confidence score), extending FineWeb into a reusable large-scale corpus for dense, sparse, hybrid, and filtered retrieval.

We use 100k dense, 10k sparse, and 10k filtered queries drawn from MS MARCO~\cite{MsMarco2018}, a collection of web search queries well suited to retrieval over FineWeb. The filtered workload contains 5,000 structured queries over scalar metadata and 5,000 text-based queries that combine content keywords with domain restrictions. Text-based filters are programmatically generated, audited by an LLM, and manually reviewed where necessary.

To generate ground truth at k=1000, we use 20 g5.8xlarge instances, each with an NVIDIA A10G GPU. End-to-end execution completes in 41.6 minutes, including 40.5 minutes for the slowest worker's search and 1.1 minutes for cross-worker merging. In total, the run consumes 13.24 GPU-hours at an EC2 cost of \$32.41. This efficiency is driven by pruning: after scanning just 2\% of rank-0's partition, fewer than 6\% of query–slice pairs require top-\(k\) updates and fewer than 0.1\% of query–block pairs require FP32 rescoring. These fractions decrease to 2\% and 0.03\% after 5\% of the search, and converge to approximately 0.1\% and 0.002\% by the search's end. These results show that \texttt{nova-bf} makes NN-search practical even at scales exceeding the majority of public embedding sets.

\section{Evaluating Nova-bf}
To demonstrate \texttt{nova-bf}'s contributions to NN-search, we examine its three design principles---heterogeneous search, work sharing, and pruning---and test its scalability. For heterogeneous search, \Cref{sec:hetro_workloads} compares the performance of each search path against prior work. \Cref{sec:abalation} measures the benefits of work sharing and pruning, ablating each feature. Finally, \Cref{sec:scaling} evaluates \texttt{nova-bf}'s strong scaling.

\begin{table}[t]
\centering
\small
\caption{Hyperparameters tuned for \texttt{nova-bf} and its baselines. }
\label{tab:parameter_tuning}
\begin{tabularx}{\columnwidth}{|l|l|X|}
\hline
\textbf{Search Type} & \textbf{System} & \textbf{Parameters Tuned} \\
\hline
Dense & FAISS & Scratch memory size \\
Dense & cuVS & Memory pool size \\
Dense & \texttt{nova-bf} & Query batch size \\
\hline
Sparse & SPARe & Memory budget \\
Sparse & cuVS & Query and corpus batch size \\
Sparse & \texttt{nova-bf} & Query batch size \\
\hline
Multi-vector & PyLate & Chunk size, memory budget, query length groups \\
Multi-vector & \texttt{nova-bf} & Memory budget \\
\hline
Filtered & Baselines & DuckDB threads per file \\
Filtered & \texttt{nova-bf} & Query batch size \\
\hline
\end{tabularx}
\end{table}

\subsection{Methodology}
All experiments run on AWS g5.8xlarge instances, equipped with one NVIDIA A10G GPU (Ampere, 24 GB GDDR6), 32 vCPUs (AMD EPYC), 128 GiB of RAM, and 25 Gbit/s of network bandwidth. We maintain a consistent software environment with Python 3.12, CUDA 13.2 (cuBLAS 13.4.1.3, cuSPARSE 12.7.10.12), PyTorch 2.15.0, Triton 3.9.0, and PyArrow 26.0.1, selected to support the latest versions of the NN-search baselines at the time of testing. For reproducibility, we publish scripts to reproduce our environment. Prior to each test run, we sweep engine and I/O hyperparameters on a subset of the data (\Cref{tab:parameter_tuning}), selecting the best-performing configuration. The selected configurations are released alongside the Supernova code, and users can reproduce our experiments on EC2 using the following command: \texttt{bench launch <target\_exp.yaml>}.

\begin{figure*}[t]
 \centering
  \includegraphics[width=\textwidth]{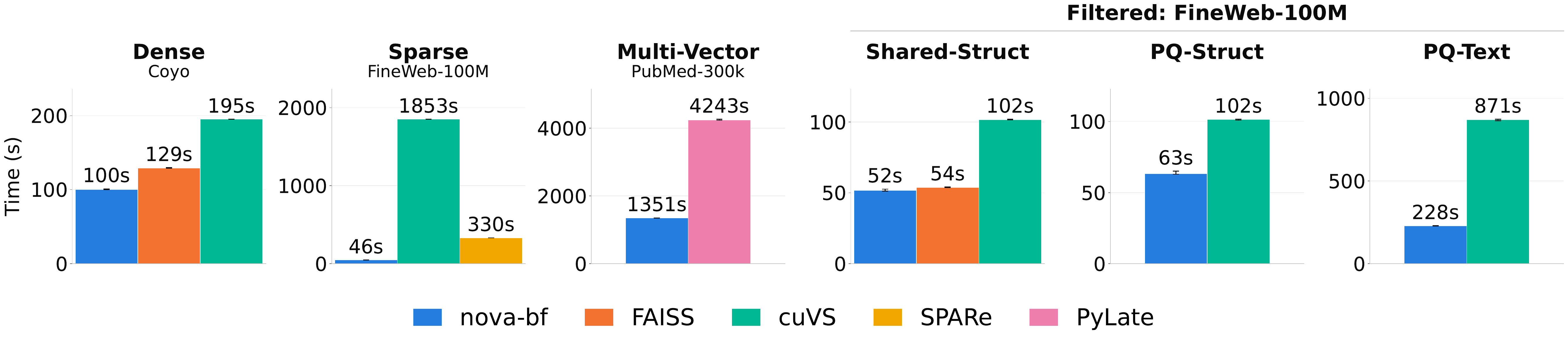}
\caption{\texttt{nova-bf} versus baselines in dense, sparse, multi-vector search, and filtered search (k=1000). \emph{Shared-Struct} refers to the experiment with a single structured (attribute) predicate applied to all queries; \emph{PQ-Struct} and \emph{PQ-Text} refer to the experiments with a different structured or text predicate per query (PQ = per-query). }
\label{fig:nova_bf_baseline_eval}
\vspace{-10pt}
\end{figure*}

\subsection{Performance Across Heterogeneous Search Workloads}
\label{sec:hetro_workloads}
We evaluate nova-bf's individual search paths against existing GPU-accelerated NN-search implementations: FAISS (v1.16.0) and cuVS (v26.10) for dense search; cuVS and SPARe (commit \texttt{e7f4ad1}) for sparse search; PyLate (v1.6.0) for multi-vector search; and DuckDB (v1.5.3) in combination with FAISS and cuVS for filtered search. FAISS and cuVS are well-established libraries for GPU-accelerated vector search. SPARe and PyLate complement these baselines: SPARe provides GPU-optimized sparse retrieval with demonstrated performance advantages over established sparse retrieval systems, while PyLate provides a PyTorch-based implementation of MaxSim scoring that preserves FP32 accuracy. As our objective is ground-truth generation, we restrict baselines to tools that preserve FP32 search accuracy, the standard full-precision representation~\cite{douze2024faiss,cuvs,caspari2026corectframeworkevaluatingembedding}. All experiments use $k=1000$.

To enable out-of-core search over S3, we develop a shared streaming harness that incrementally processes the corpus using each library's native search method and merges per-file results into a global top-$k$.\footnote{To merge results, we selected \href{https://github.com/facebookresearch/faiss/blob/6ccfd5f9be2283ebc037564bb45c6ba63b71e96a/faiss/python/extra_wrappers.py\#L231-L266}{FAISS's CPU-based implementation}. We also evaluated a non-blocking version of the GPU-resident merge strategy used in NVIDIA's \href{https://github.com/rapidsai/cuvs/blob/24ee1bf1cb17cad0ac611e39643af39ee1870124/python/cuvs_bench/cuvs_bench/generate_groundtruth/__main__.py\#L195-L235}{ground-truth generation tool}, but found the CPU-based approach faster.} The harness uses the same S3 reader as Supernova, with settings tuned once per dataset and shared across systems, except for filtered search, where differences in memory usage and filtering strategy motivate per-system, per-search tuning. To verify that we capture search performance rather than harness overhead, we measure per-stage execution times across all experiments. On every unfiltered workload, non-search time (I/O wait, batching wrappers, and harness bookkeeping) accounts for at most 1.93\% of each baseline's runtime. On filtered workloads, we observe negligible harness overhead, with runtime dominated by search and filter evaluation or, when computational costs are sufficiently low, by I/O.

We evaluate each system over three rounds, rotating the system order and executing each run in a fresh process. To isolate steady-state performance, each run consists of an untimed warm-up over a single file followed by a timed pass over the full corpus. We report median runtime, with error bars indicating the minimum and maximum across rounds in figures. Setup costs, such as kernel compilation, are excluded from timing. Search timing ends once the final top-$k$ results reside in host memory, excluding the time spent writing results to storage.

\subsubsection{Dense}
We compare nova-bf's dense search performance against cuVS and FAISS using Coyo-VE and 25,000 dense queries. \Cref{fig:nova_bf_baseline_eval} shows that \texttt{nova-bf} achieves speedups of 1.29$\times$ and 1.95$\times$ over FAISS and cuVS, respectively. While \texttt{nova-bf} outperforms both baselines, these speedups are smaller than the 2.17$\times$ and 3.65$\times$ achieved on Pes2o-VE (\Cref{fig:ground_truth_motivation}). Analysis shows that although both datasets use FP16 pruning for over 95\% of the scan, the pruning rate differs substantially. By the midpoint of processing Pes2o-VE, only 11\% of queries in a slice require any FP32 rescoring, and only 0.19\% of score blocks require rescoring. On the smaller Coyo-VE corpus, these proportions increase to 64\% and 1.7\%, respectively.

This illustrates an important property of nova-bf's design: pruning becomes more effective with larger corpora. Assuming rows arrive in random order, after scanning $n$ rows, a new row has approximately a $k/n$ probability of entering the running top-$k$. For a slice containing \(m\) rows, the probability that no row enters the top-\(k\) is approximately $(1-k/n)^m \approx e^{-km/n}$. Applying this model to Coyo-VE and Pes2o-VE (15.4M and 88.4M vectors, respectively, with $k=1000$) predicts substantially higher pruning rates for Pes2o-VE, consistent with our empirical observations.

\subsubsection{Sparse}
\label{sec:sparse_eval}
Using a 100M subset of Q-FineWeb-10B and its 10,000 sparse queries, we compare against cuVS and SPARe \cite{Spare2024}, which provides both matrix-based and term-wise GPU scoring algorithms. As SPARe's open-source implementation only supports single-query execution, we extend it to enable batched search. We additionally incorporate nova-bf's query-vocabulary projection optimization into both baselines to improve their performance. Based on preliminary experiments, we select batched matrix scoring as SPARe's scoring algorithm and enable vocabulary projection for both SPARe and cuVS.

\Cref{fig:nova_bf_baseline_eval} shows that \texttt{nova-bf} achieves speedups of 7.1$\times$ and 39.9$\times$ over SPARe and cuVS, respectively. This gap primarily stems from their different scoring approaches. Both baselines process every document nonzero against every query. In contrast, \texttt{nova-bf} constructs posting lists for each slice and, except for the most frequent 64 query tokens, only computes scores for queries and documents with token overlap. Profiling with 32 files shows that our approach reduces scoring time from 532~s and 74~s for cuVS and SPARe, respectively, to 4.5~s for \texttt{nova-bf}, including posting-list construction. Additionally, pruning eliminates scoring for 73\% of query-block pairs. However, as shown in \Cref{sec:abalation}, these savings do not translate into an end-to-end speedup for this workload.

\subsubsection{Multi-Vector}
Using a 300k subset of PubMed-MV (104M token-level embeddings) and 10,000 multi-vector queries, we compare \texttt{nova-bf} against PyLate, a library for ColBERT-style multi-vector retrieval. For fairness, we extend PyLate's scoring function to support batched search across both queries and documents. PyLate requires token sets to be padded to a common length within each batch, introducing redundant computation. To minimize overhead, we group queries and documents by token count and process the corpus in blocks, tuning the final grouping strategy. Together, modifications and tuning reduce PyLate's runtime by approximately 20$\times$ (3,660~s$\xrightarrow{}$184~s) on a four-file subset of PubMed-MV.

\Cref{fig:nova_bf_baseline_eval} shows that \texttt{nova-bf} achieves a 3.14$\times$ speedup over PyLate. Profiling attributes this speedup to a combination of multi-vector pruning and specialized kernels that eliminate the need for padding. Even before pruning takes effect, nova-bf's MaxSim path is 1.2$\times$ faster than PyLate's. Despite tuning PyLate's length bucketing, padding still accounts for 18\% of its matrix multiplication work, whereas \texttt{nova-bf} scores token sets at their original lengths. The majority of the speedup, however, comes from pruning. After activation, pruning eliminates 98.7\% of query-document pairs from FP32 scoring, reducing per-file search time from 35~s to 12.4~s.

\subsubsection{Filtered}
Using a 100M subset of Q-FineWeb-10B, we compare \texttt{nova-bf}, FAISS, and cuVS, pairing the baselines with DuckDB to evaluate text and Boolean filters. While cuVS supports shared and per-query bitmaps, to our knowledge, FAISS's GPU brute-force interface\footnote{\url{https://github.com/facebookresearch/faiss/blob/v1.16.0/faiss/gpu/GpuDistance.h\#L32-L113}} does not support filtering. To enable filtered search, we gather matching vectors before passing them to FAISS's standard search path. We evaluate three scenarios, each with 5,000 queries: a single shared filter with 50.7\% selectivity, per-query structured filters with a mean selectivity of 34.6\%, and per-query text filters with less than 1\% mean selectivity. We use cuVS as a baseline for per-query filters, as FAISS would require separate search calls for each distinct filter. For fairness, both baselines incorporate general-purpose optimizations: we parallelize filter evaluation across readers, overlap it with search, and tune DuckDB's thread count. Each distinct filter is evaluated once per file, and queries and files without matching vectors are skipped.

Under a single structured filter, \texttt{nova-bf} achieves runtime comparable to FAISS and outperforms cuVS by 1.96$\times$ (see \Cref{fig:nova_bf_baseline_eval}). Profiling shows that both FAISS and \texttt{nova-bf} are I/O-bound, reading the corpus near the bandwidth limit while the GPU remains idle approximately 50\% of the time. In contrast, cuVS is GPU-bound, with the majority of its GPU time (74\%) spent in top-k selection. Both FAISS and \texttt{nova-bf} use threshold-based selection, discarding most scores with a single comparison; in contrast, cuVS performs radix-based top-k selection over all candidate scores, leading to higher GPU computation. This also holds for per-query structured filters, where filter evaluation is not the primary bottleneck (cuVS's GPU is idle 8\% of the time) and \texttt{nova-bf} achieves a 1.61$\times$ speedup.

\begin{table}[t]
    \centering
    \caption{Impact of work sharing and pruning on end-to-end search runtime, with runtime rounded to the nearest second.}
    \label{tab:nova_bf_ablation}
    \begin{tabular}{l|rr|r}
        \hline
        \textbf{Feature} & \multicolumn{2}{c|}{\textbf{Runtime (s)}}
        & \textbf{Speedup} \\
        & \textbf{Off} & \textbf{On} & \\
        \hline
        Work sharing       & 719~s   & 624~s & 1.15$\times$ \\
        Dense pruning        & 1,019~s & 464~s & 2.20$\times$ \\
        Multi-vector pruning & 3,524~s & 1,352~s & 2.61$\times$ \\
        Sparse pruning (10k queries)   & 46~s & 47~s & 0.99$\times$ \\
        Sparse pruning (100k queries)  & 278~s & 213~s & 1.31$\times$ \\
        \hline
    \end{tabular}
    \vspace{-10pt}
\end{table}

For per-query text filters, \texttt{nova-bf}'s 3.82$\times$ speedup stems from more efficient filter evaluation. In cuVS's search, the GPU spends 98\% of its runtime waiting for DuckDB to evaluate text filters. Whereas DuckDB tokenizes entire documents before discarding irrelevant words, \texttt{nova-bf} scans each document once, retaining only words within the query vocabulary.  Microbenchmarking shows that \texttt{nova-bf} generates identical word-match bitmaps 8.4$\times$ faster than DuckDB (1.5 s vs. 12.6 s). Together, these results highlight the importance of optimizing both filter evaluation and GPU search.

\subsection{Ablation: Work Sharing and Pruning}
\label{sec:abalation}
To understand the impact of work sharing and pruning, we perform an ablation study using a 100M-vector subset of Q-FineWeb-10B. We first compare executing Q-FineWeb-10B's dense (100k queries), sparse (10k queries), and filtered (10k queries) searches separately versus as a single unified run. We then compare the runtime of dense and sparse search with/without pruning. Finally, using a 300k-document subset of PubMed-MV ($\approx$104M token-level vectors) and its 10k query set, we measure the impact of multi-vector pruning. For pruning experiments, we reuse the configurations found by tuning in \Cref{sec:hetro_workloads}. For work-sharing experiments, we use the same I/O configuration across all searches, selected to stay within the memory limits of the unified run.

As shown in \Cref{tab:nova_bf_ablation}, work sharing provides a 1.15$\times$ speedup, improving runtime by reducing redundant I/O. Similarly, \Cref{tab:nova_bf_ablation} shows that dense and multi-vector pruning provide 2.20$\times$ and 2.61$\times$ speedups, respectively, while sparse pruning with 10k queries appears to have no impact. Profiling shows that the benefits of pruning depend on the proportion of runtime spent on query-dependent operations, primarily scoring and top-$k$ selection. With 10k sparse queries, scoring and top-k selection account for 44\% of runtime (17\% and 27\%). As a result, although sparse pruning reduces kernel time, end-to-end runtime is largely unaffected (46.4~s vs. 46.8~s). We reran the sparse ablation test with 100k queries, increasing the proportional cost of scoring and top-\(k\) selection. In this setting, pruning reduces end-to-end runtime from 278.3~s to 213.1~s, illustrating that pruning can improve performance for compute-bound sparse searches. Together, these results demonstrate the effectiveness of nova-bf's work-sharing and pruning mechanisms.

\subsection{Scaling}
\label{sec:scaling}
\begin{figure}[t]
 \centering
  \includegraphics[width=\columnwidth]{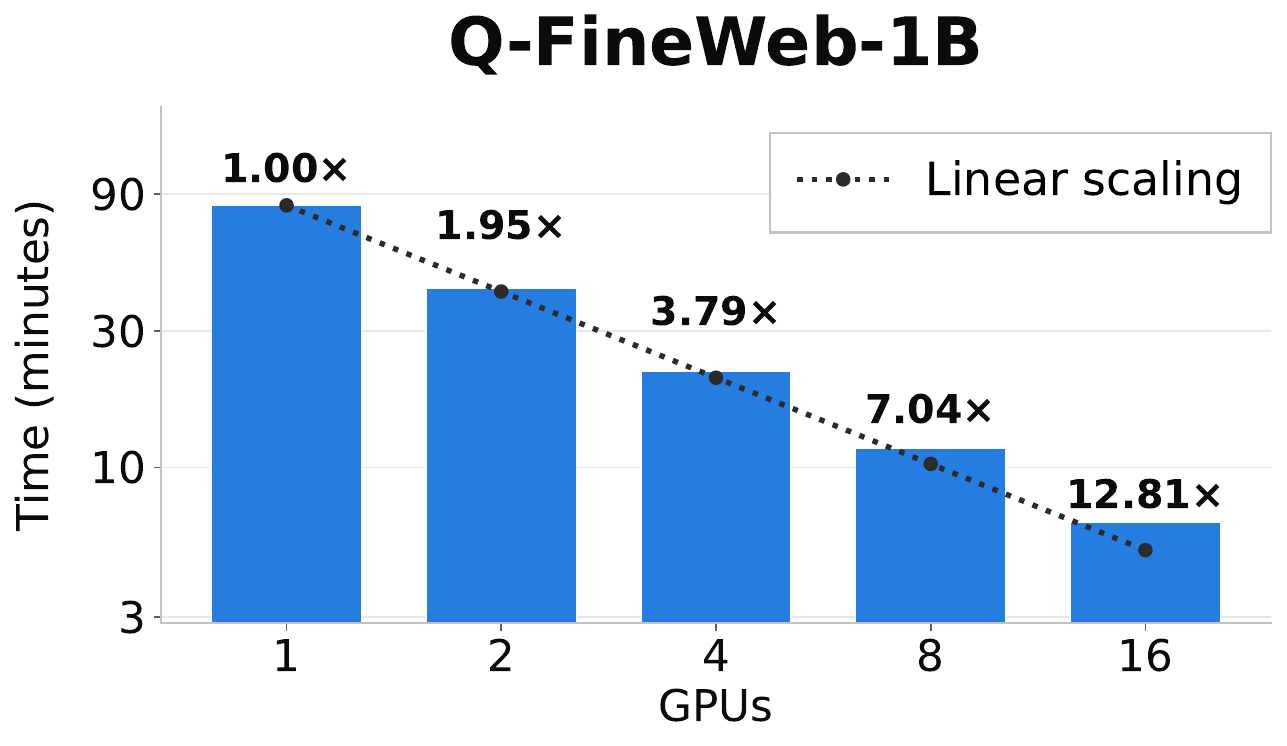}
\caption{Strong scaling with 1--16 GPUs on a billion-row subset of Q-FineWeb-10B with 120k queries (100k dense, 10k sparse, and 10k filtered).}
\label{fig:strong_scaling}
\vspace{-10pt}
\end{figure}

To study nova-bf's scaling, we measure end-to-end runtime on a billion-vector subset of Q-FineWeb-10B with 120k dense, sparse, and filtered queries. We use 1, 2, 4, 8, and 16 A10G GPUs (g5.8xlarge instances), excluding warm-up and write costs from runtime. \Cref{fig:strong_scaling} shows that \texttt{nova-bf} achieves favorable but sublinear scaling. This behavior is largely due to merge costs, which account for a larger fraction of runtime as the number of GPUs increases. With 2 GPUs, merging accounts for only 1.5\% of the runtime (37.3~s), increasing to 9.4\% (36.3~s) with 16 GPUs. If we exclude merge costs, nova-bf's scaling improves, with speedups of 2.0$\times$, 3.91$\times$, 7.46$\times$, and 14.2$\times$ on 2, 4, 8, and 16 GPUs, respectively.

Beyond merging, scaling is limited primarily by the initial S3 read and top-\(k\) threshold convergence. Although exchanging top-k thresholds in larger clusters accelerates convergence, the pre-convergence period accounts for a larger proportion of per-worker runtime. For example, reaching 90\% pruning of dense query–slice pairs takes 513~s on one GPU and a median of 77.7~s on 16 GPUs, accounting for 10\% and 22\% of search time, respectively. Future work could explore more frequent threshold exchanges early in the search.

\section{Conclusion}
This work presented Supernova, an open-source framework for constructing large-scale vector search benchmarks, alongside three benchmarks to support future retrieval research. Supernova supports distributed embedding generation, ground-truth computation, and VDB evaluation across dense, sparse, multi-vector, and filtered workloads. Using Supernova, we constructed Coyo-VE and PubMed-MV and released Q-FineWeb-10B, containing 10 billion dense and 10 billion sparse vectors with associated text and metadata. For Q-FineWeb-10B, Supernova computed results for 120,000 queries (k=1000) in under 45 minutes for \$32.41 in EC2 compute costs. In summary, Supernova makes large-scale benchmark generation more accessible, enabling researchers to develop new benchmarks as vector search workloads evolve.

Several directions remain for future work. Better CPU-GPU overlap could improve embedding generation. Future work could explore combining projection-based approaches with Supernova's pruning. Finally, our work highlights the need for specialized FP32 multi-vector search kernels.\footnote{ChatGPT \cite{chatgpt2026} was used to improve the grammar and phrasing of this work.}

\section*{Acknowledgments}
This material is based upon work supported by the U.S. Department of Energy (DOE), Office of Science, Office of Advanced Scientific Computing Research, including the TIDES project at Argonne National Laboratory, under Contract No. DE-AC02-06CH11357. This research also used resources of the Argonne Leadership Computing Facility, a DOE Office of Science user facility. Additionally, this material is based upon work supported by the National Science Foundation Graduate Research Fellowship Program under Grant No. 2137424. Any opinions, findings, and conclusions or recommendations expressed in this material are those of the author(s) and do not necessarily reflect the views of the National Science Foundation.

\bibliographystyle{IEEEtran}
\bibliography{main}

\end{document}